%% file: paper.tex
\pdfoutput=1
\documentclass[11pt]{article}
\usepackage[letterpaper,margin=1in]{geometry}
\input{preamble}
\usepackage[numbers,sort&compress]{natbib}
\numberwithin{equation}{section}

\title{First-Fit Uses Fewer Than $(3+2\sqrt{2})\,\omega$ Colors\\ on Nonempty Interval Graphs}
\author{Sajad Faghfoor Maghrebi\\
  {\small University of Toronto}\\
  {\small\texttt{smaghrebi@cs.toronto.edu}}}
\date{}

\begin{document}
\maketitle

\begin{abstract}
First-Fit gives each arriving vertex the smallest positive integer unused by its earlier neighbors.
On a nonempty interval graph of clique number~$\omega$, an optimal coloring uses $\omega$ colors.
We prove that First-Fit uses at most $1+(3+2\sqrt2)(\omega-1)$ colors in every arrival order.
This improves the classical upper bound of~$8$ on the worst-case ratio, and a recent bound of~$4+2\sqrt2$, to
$3+2\sqrt2<5.83$. Kierstead, Smith and Trotter proved a lower bound of~$5$.

To prove the bound, we find a point on the line covered by intervals of many distinct colors.
Using the column construction of Pemmaraju, Raman and Varadarajan, we track a shrinking set
of candidate points through the colors in increasing order. Starting with color~$2$, we charge a point when the current color covers
neither the point nor any of its current neighbors. Charging less at the ends of each run of such points and more toward
the middle lets us bound the number of missing colors with a single potential.
We also prove that $3+2\sqrt2$ is optimal for the class of per-height certificates defined here.
The proofs are formalized and checked in Lean.\footnote{The Lean formalization is available at
\url{https://github.com/sfmqrb/lean-verifications-firstfit-intervals}.}
\end{abstract}

\input{sec_intro}
\input{sec_overview}
\input{sec_prelim}
\input{sec_rule}
\input{sec_proof}
\input{sec_limits}
\input{sec_discussion}

\section*{Acknowledgments}

The author is deeply grateful to Allan Borodin for his generous advice and encouragement and for his guidance
on the direction of this work.

\paragraph{Use of AI tools and Lean Formalization.} The author used Claude (Anthropic) and GPT (OpenAI) to develop
and check proofs, write the Lean formalization, and draft and edit the text.
The Lean~4 formalization with Mathlib proves \cref{thm:main} for every finite nonempty interval graph, every Grundy
coloring and every arrival order, and proves the numbered results of
\cref{sec:prelim,sec:rule,sec:proof,sec:limits}. The Lean kernel checked the formalized proofs using only the standard
axioms. The source package explains how the definitions are encoded.
We do not formalize the historical bounds on~$R$, including $R\ge5$, the two estimates used to derive the factor~$8$ in
\cref{sec:overview}, or the running time in \cref{sec:discussion}.
The author is responsible for the content of this paper.

\renewcommand{\bibfont}{\small}
\setlength{\bibsep}{4pt plus 1pt minus 1pt}
\bibliographystyle{plainnat}
\bibliography{refs}

\end{document}

%% file: preamble.tex
\usepackage[T1]{fontenc}
\usepackage[utf8]{inputenc}
\usepackage{lmodern}
\usepackage{amsmath,amssymb,amsthm,mathtools}
\usepackage{enumitem}
\usepackage{booktabs,array}
\usepackage{xcolor}
\usepackage{microtype}
\usepackage{tikz}
\usetikzlibrary{decorations.pathreplacing}
\usepackage[colorlinks=true,linkcolor=blue!50!black,citecolor=green!35!black,urlcolor=blue!50!black]{hyperref}
\newcommand{\doi}[1]{\href{https://doi.org/#1}{doi: \nolinkurl{#1}}}
\usepackage[capitalise,nameinlink]{cleveref}\crefname{figure}{Figure}{Figures}

\usepackage{aliascnt}
\newcommand{\sharedthm}[2]{\newaliascnt{#1}{theorem}\newtheorem{#1}[#1]{#2}\aliascntresetthe{#1}%
  \crefname{#1}{#2}{#2s}\Crefname{#1}{#2}{#2s}}
\theoremstyle{plain}
\newtheorem{theorem}{Theorem}[section]
\sharedthm{lemma}{Lemma}
\sharedthm{corollary}{Corollary}
\sharedthm{proposition}{Proposition}
\sharedthm{claim}{Claim}
\theoremstyle{definition}
\sharedthm{definition}{Definition}
\sharedthm{construction}{Construction}
\theoremstyle{remark}
\sharedthm{remark}{Remark}

\newcommand{\chiFF}{\chi_{\mathrm{FF}}}
\newcommand{\stC}{\ensuremath{\mathsf{C}}}
\newcommand{\stS}{\ensuremath{\mathsf{S}}}
\newcommand{\stQ}{\ensuremath{\mathsf{Q}}}
\newcommand{\iv}[1]{[\,#1\,]}

%% file: sec_intro.tex
\section{Introduction}\label{sec:intro}

First-Fit colors the vertices of a graph online: it assigns each vertex, on arrival, the least positive integer
unused by its earlier neighbors. The number of colors it uses depends on the arrival order, even for four intervals.
Consider the intervals $I_i=[i,i+1]$ for $i=0,1,2,3$, with intersecting intervals adjacent.
In the order $I_0,I_1,I_2,I_3$, First-Fit alternates between colors~$1$ and~$2$.
In the order $I_0,I_3,I_1,I_2$, both end intervals receive color~$1$.
Then $I_1$ receives color~$2$, leaving $I_2$ with a neighbor of each color and forcing color~$3$~\citep[see also][Figs.~1--2]{KST2016}.

An interval graph~$G$ is the intersection graph of a finite indexed family of nonempty real intervals, with distinct vertices adjacent
exactly when their intervals meet. Its clique number $\omega(G)$ equals the largest number of intervals
containing a common point (see \cref{sec:prelim} and~\citep[proof of Theorem~7.1]{FG1965}).
In a suitable order, First-Fit itself uses just $\omega(G)$ colors, the minimum possible~\citep{KST2016,YB2012}.
The question is how much a different order can increase this number.
Let $\chiFF(G)$ be the largest number of colors that First-Fit uses on~$G$ over all arrival orders. The \emph{performance ratio} of First-Fit on interval graphs is
$R=\sup_G\chiFF(G)/\omega(G)$, where $G$ ranges over all nonempty interval~graphs.

For nonempty graphs we use the following local description of First-Fit, which does not refer to the arrival order.
A \emph{Grundy coloring} with $m$ colors is a proper coloring with colors $1,\dots,m$ in which
color~$m$ occurs and every vertex of color~$i$ has a neighbor of each color $j<i$. A coloring produced by First-Fit is a Grundy coloring,
because a vertex that receives color~$i$ has earlier neighbors of all colors $j<i$ (\cref{sec:discussion} recalls the
converse).

\begin{theorem}[main theorem]\label{thm:main}
For every nonempty interval graph~$G$, every Grundy coloring of~$G$, and hence First-Fit in every order,
uses at most $1+(3+2\sqrt2)\bigl(\omega(G)-1\bigr)$ colors. In particular, $R\le3+2\sqrt2<5.83$.
\end{theorem}

For each nonempty interval graph, the ratio $\chiFF(G)/\omega(G)$ is therefore strictly less than $3+2\sqrt2$,
since $1+(3+2\sqrt2)\bigl(\omega(G)-1\bigr)<(3+2\sqrt2)\,\omega(G)$. Taking the supremum gives only the weak~inequality.

\paragraph{Known bounds.}
Kierstead proved the first linear bound, $\chiFF(G)\le 40\,\omega(G)$~\citep{Kie1988}.
Kierstead and Qin lowered the factor to $25.72$~\citep{KQ1995}.
Pemmaraju, Raman and Varadarajan introduced the column construction and proved $R\le10$~\citep{PRV2004}.
Brightwell, Kierstead and Trotter (unpublished, see~\citep{PRV2011,KST2016}) and Narayanaswamy
and Subhash Babu~\citep{NSB2008} observed that the same construction gives $R\le8$.
In a separate note, kou1353~\citep[Theorem~1]{Kou2026} proves $R\le4+2\sqrt2$.

On the lower-bound side, Witsenhausen~\citep{Wit1976} and Chrobak and \'Slusarek~\citep{CS1988}
proved $R\ge4$. Chrobak and \'Slusarek~\citep[Sec.~5]{CS1988} also reported a bound of $4.4$ without detailing the construction.
The lower bound rose to $4.45$ with \'Slusarek~\citep{Slu1993} and to $5$ with Kierstead, Smith and Trotter~\citep{KST2016}.
Together with \cref{thm:main}, the bounds now give $5\le R\le3+2\sqrt2$.

For closed unit intervals, the exact worst case is $2\omega-1$ colors~\citep{CS1988,EL2005}.
Our opening example attains this bound for $\omega=2$. Krekelberg and Liu~\citep{KL2026}
study the case where open and closed unit intervals may occur together.

\subsection{The proof idea}

\paragraph{Finding one point.}
Fix an interval representation and a Grundy coloring with $m$ colors. To prove \cref{thm:main}, it suffices to find a point
covered by intervals of at least $1+(m-1)/(3+2\sqrt2)$ distinct colors,
since the intervals containing that point form a clique.
We find the point by following the colors in increasing order, calling each color a \emph{height}.
All the choices below are made in the analysis of the completed coloring.

\paragraph{Keeping a column alive.}
We use the column construction of Pemmaraju, Raman and Varadarajan~\citep{PRV2004}.
The \emph{columns}, our candidate points, are the distinct left endpoints in a closed, bounded representation
obtained by shrinking the given intervals (\cref{sec:prelim}).
Initially we keep the columns covered by color~$1$.
At each subsequent height, a remaining column is \emph{covered} if an interval of that color contains it.
An uncovered column is \emph{supported} if either of its immediate neighbors among the remaining columns
is covered, and \emph{quiet} otherwise. Covered and supported columns always stay.
This alone guarantees that some column survives to height~$m$ in a Grundy coloring
(\cref{lem:tall}, following~\citep[Lemma~4.2]{PRV2011}).

\paragraph{Accounting for missing colors.}
Each initially retained column starts with zero credit. Above height~$1$, a covered column earns one unit
and a supported column keeps its credit. A quiet column pays its charge if it can and leaves otherwise.
Choose a column~$e$ of largest credit among the survivors at height~$m$.
Its potential at each height is its credit multiplied by a fixed factor of at least two, minus the credits
of its two current neighbors, with zero for a missing neighbor.
This potential starts at zero and ends nonnegative, since neither final neighbor has more credit than~$e$.
We bound its increase at each covered height and guarantee a drop of at least a fixed amount
at each uncovered height. Summing over the heights bounds the number of colors missing at~$e$.

\paragraph{Why the position matters.}
Consider the proposed changes in the potentials before any column is deleted.
A quiet column's charge contributes negatively to its own potential and positively to its neighbors' potentials.
A supported column already benefits from a covered neighbor's gain. If the other neighbor is quiet,
its payment must be small enough to preserve that benefit.
Such a neighbor is always at the end of a run of consecutive quiet columns.
Farther inside the run, a quiet column must pay enough to offset its neighbors' payments on both sides.
Our \emph{run rule} therefore charges less at the ends and more toward the middle.
\Cref{sec:overview} shows why this distinction matters even for a run of four columns.

\paragraph{The limit of the method.}
The \emph{status row} lists the remaining columns from left to right, marking each as covered,
supported or quiet. We allow the credit rule to depend on this entire row, not only on the quiet run containing a column.
A \emph{per-height certificate} specifies the weights in the potential and bounds its proposed change
at every position of every status row containing a covered column.
We determine the best factor that such a certificate can give.

\begin{theorem}[informal version of \cref{thm:cert-bound,thm:limit,prop:variants}]\label{thm:limit-informal}
Initialize as in \cref{con:run}. Suppose credit changes depend only on the current status row. Covered and supported columns never lose
credit, quiet columns never gain credit, and a column is removed exactly when it is quiet and unable to pay.
Let $\lambda,\nu,\mu\ge0$ and $\theta>0$. Weigh a column's credit by $\nu$ and subtract $\mu$ times
the sum of its neighbors' credits. Suppose that on every status row containing a covered column,
the change in this potential, computed before deletions, is at most $\lambda-\theta$ at each covered
column and at most $-\theta$ elsewhere. Then every Grundy coloring of a nonempty interval graph~$G$ uses
at most $1+(\lambda/\theta)\bigl(\omega(G)-1\bigr)$ colors, and $\lambda/\theta\ge3+2\sqrt2$.
The run rule attains the lower bound at $q=\sqrt2-1$. The lower bound on $\lambda/\theta$ also holds
with unequal nonnegative left and right weights or with symmetric nonnegative weights out to any fixed distance.
\end{theorem}

The lower bound on $\lambda/\theta$ concerns the certificate, not First-Fit itself.
It leaves open whether First-Fit can be forced above the ratio~$5$.

\paragraph{Formalization.}
The accompanying Lean~4~\citep{MU2021} development with Mathlib~\citep{Mathlib2020}
proves the First-Fit bound, the run-rule certificate and the limits in \cref{sec:limits}.
It also proves the existence of the point with many colors in the original interval representation.
The source package identifies the Lean declarations for each result.

%% file: sec_overview.tex
\section{The run rule at \texorpdfstring{$q=1/2$}{q = 1/2}}\label{sec:overview}

As a warm-up, we prove the weaker bound $m\le1+6(\omega-1)$ with rational charges.
For a column~$e$ covered at $R_e$ heights, including height~$1$, it suffices to show
$m-R_e\le5(R_e-1)$, since $R_e\le\omega$.
In words, each covered height after the first must account for at most five uncovered heights on~average.

\paragraph{A single count.}
Narayanaswamy and Subhash Babu~\citep[proof of Theorem~2]{NSB2008} use a different retention rule.
With their parameter set to~$4$, they continue above color~$m$ with empty coverage rows.
Let $T\ge m$ be the last nonempty height. For a column surviving to~$T$, they bound the number of supported heights
by $T/2$ and the number of quiet heights by three times the number of covered heights.
This gives at least $T/8\ge m/8$ covered heights. Joret and Milans~\citep[Sec.~2]{JM2011}
use a related test on suffixes for chain partitions of posets.

We stop at height~$m$ and count supported and quiet heights together.
Each column covered at height~$1$ starts with zero credit. We discard the rest.
At later heights a covered column earns~$1$, a supported column keeps its credit and a quiet column
pays a charge or leaves if it cannot pay. For a surviving column~$e$, let $\Phi_e$ be $5/2$ times
its credit minus its neighbors' credits, using zero for a missing neighbor.
We aim for a rise of at most $5/2$ at a covered height and a drop of at least $1/2$ elsewhere.
Their ratio gives the desired factor of five.

\input{fig_run}

\paragraph{Why a uniform charge fails for these targets.}
Suppose first that all quiet columns are charged equally, as in the note by kou1353~\citep[Table~2]{Kou2026}.
Consider our potential at height~$4$ in \cref{fig:run}, before deletions.
With a uniform charge~$t$, the proposed drop at the supported column~$u_3$ is $1-t$, since
$u_2$ earns~$1$ and $u_4$ is charged~$t$.
A drop of at least $1/2$ requires $t\le1/2$.
At $u_5$ and both its neighbors the charge is~$t$, so the proposed drop at $u_5$ is
$(5/2)t-2t=t/2$. A drop of at least $1/2$ now requires $t\ge1$, a contradiction.

\paragraph{The run rule at $q=1/2$.}
A quiet neighbor of a supported column lies at a run end, as $u_4$ does in \cref{fig:run}.
We therefore keep the end charges small and increase the charge toward the middle.
A quiet column with $a$ consecutive quiet columns to its left and $b$ to its right faces the charge
\[
  c(a,b)=(1-2^{-a-1})(1-2^{-b-1}).
\]
At height~$4$ in \cref{fig:run} the four charges, from left to right, are $15/32$, $21/32$, $21/32$ and $15/32$.
The proposed drop at $u_3$ is now $1-15/32=17/32$.
At $u_5$ it is $(5/2)(21/32)-15/32-21/32=33/64$.
Both exceed $1/2$.

\paragraph{Checking every position.}
If $e$ is covered, $\Phi_e$ rises by at most $5/2$, since $e$ earns~$1$ and neither neighbor is quiet, so neither pays.
If $e$ is supported, at least one neighbor earns~$1$, contributing $-1$ to the change in~$\Phi_e$.
The other side costs at most $1/2$, since a quiet neighbor is then at a run end, where the charge is below~$1/2$.
If $e$ is quiet, the proposed decrease is
\[
  \tfrac52 c(a,b)-c(a-1,b+1)-c(a+1,b-1)=\tfrac12+2^{-a-b-3}.
\]
Here a cost with an argument $-1$ is zero.
These are proposed changes, computed before deletions. When a neighbor dies, its proposed credit is negative,
while the credit on that side after deletion is nonnegative. So deletion can only lower $\Phi_e$ relative to the proposed value.

\paragraph{Summing over heights.}
Choose a surviving column~$e$ of largest final credit. Some column survives by \cref{lem:tall}.
Its potential starts at zero and ends nonnegative, since neither final neighbor has more credit than~$e$.
There are $R_e-1$ opportunities for an increase and $m-R_e$ required decreases.
Summing gives $0\le(5/2)(R_e-1)-(m-R_e)/2$, which rearranges to $m-R_e\le5(R_e-1)$, as desired.
The general rule in \cref{sec:rule} varies, through a parameter~$q$, both the charges and the coefficient of the column's
own credit. Optimizing the resulting bound in \cref{sec:q} reduces the factor from $6$ to $3+2\sqrt2$.

%% file: fig_run.tex
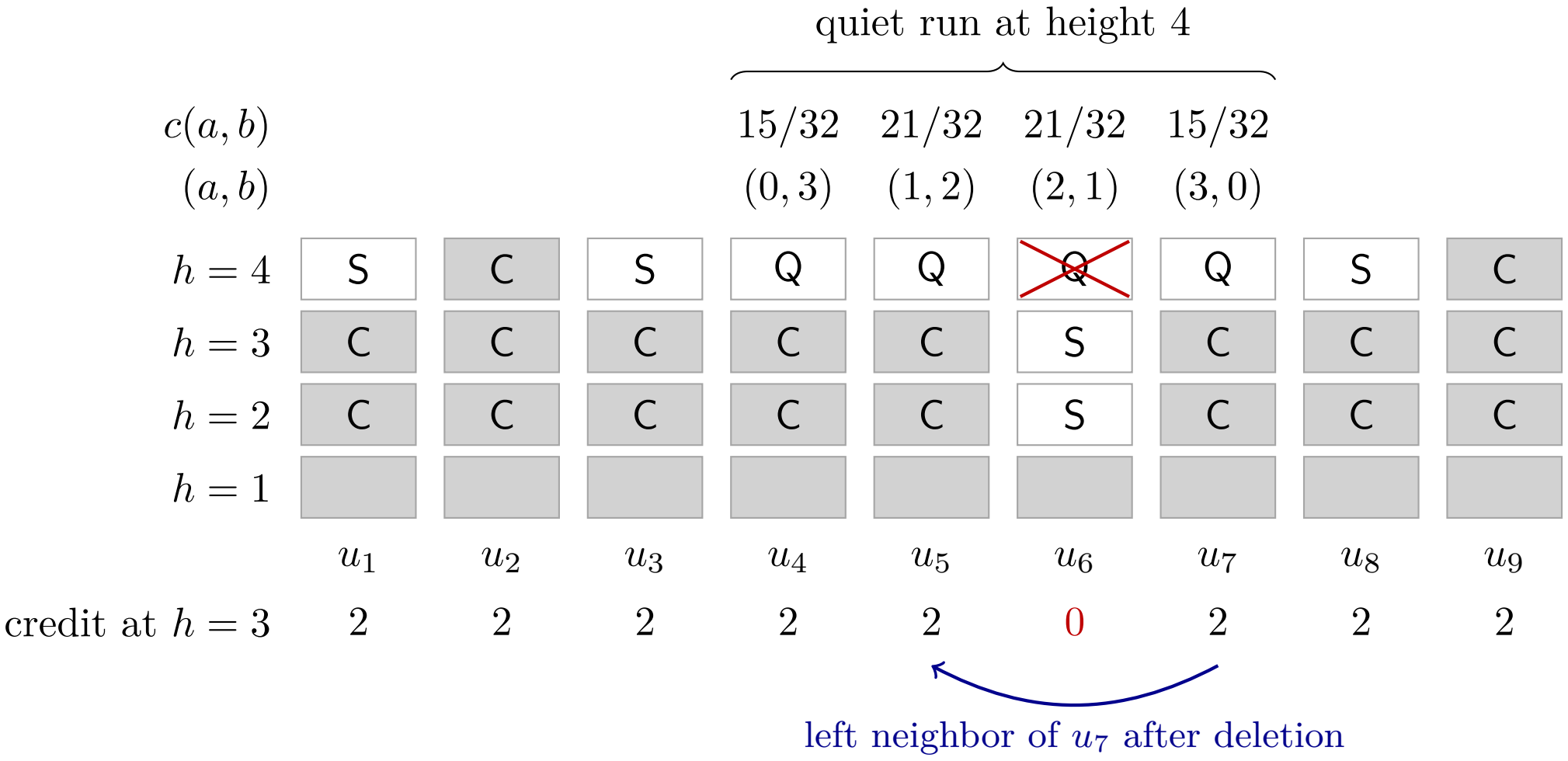
\begin{figure}[htbp]
\centering
\begin{tikzpicture}[x=1.22cm,y=0.62cm,font=\small]
  \foreach \i in {1,...,9} \fill[gray!35] (\i-0.4,0.58) rectangle (\i+0.4,1.42);
  \foreach \h in {2,3} \foreach \i in {1,2,3,4,5,7,8,9} \fill[gray!35] (\i-0.4,\h-0.42) rectangle (\i+0.4,\h+0.42);
  \foreach \i in {2,9} \fill[gray!35] (\i-0.4,3.58) rectangle (\i+0.4,4.42);
  \foreach \i in {1,...,9} \foreach \h in {1,...,4} \draw[gray!70] (\i-0.4,\h-0.42) rectangle (\i+0.4,\h+0.42);
  \foreach \h in {2,3} {
    \foreach \i in {1,2,3,4,5,7,8,9} \node at (\i,\h) {$\stC$};
    \node at (6,\h) {$\stS$};
  }
  \foreach \i/\s in {1/S,2/C,3/S,4/Q,5/Q,6/Q,7/Q,8/S,9/C} \node at (\i,4) {$\mathsf{\s}$};
  \draw[red!75!black,thick] (5.62,3.62) -- (6.38,4.38);
  \draw[red!75!black,thick] (5.62,4.38) -- (6.38,3.62);
  \foreach \h in {1,...,4} \node[left] at (0.5,\h) {$h=\h$};
  \node[left] at (0.5,5.1) {$(a,b)$};
  \node[left] at (0.5,5.95) {$c(a,b)$};
  \foreach \i/\p/\c in {4/{(0,3)}/{15}, 5/{(1,2)}/{21}, 6/{(2,1)}/{21}, 7/{(3,0)}/{15}} {
    \node at (\i,5.1) {$\p$};
    \node at (\i,5.95) {$\c/32$};
  }
  \draw[decorate,decoration={brace,amplitude=4pt}] (3.6,6.6) -- (7.4,6.6)
    node[midway,above=5pt] {quiet run at height $4$};
  \foreach \i in {1,...,9} \node at (\i,0) {$u_{\i}$};
  \node[left] at (0.5,-0.85) {credit at $h=3$};
  \foreach \i in {1,2,3,4,5,7,8,9} \node at (\i,-0.85) {$2$};
  \node[text=red!75!black] at (6,-0.85) {$0$};
  \draw[->,thick,blue!55!black] (7,-1.45) to[bend left=28]
    node[below,font=\footnotesize] {left neighbor of $u_7$ after deletion} (5,-1.45);
\end{tikzpicture}
\caption{One height of the run rule at $q=1/2$. Gray cells mark coverage.
At height~$4$, the two middle columns of the quiet run face a larger charge than the two ends.
Column~$u_6$ cannot pay $21/32$ and dies, so $u_5$ becomes the left neighbor of~$u_7$.}
\label{fig:run}
\end{figure}

%% file: sec_prelim.tex
\section{Columns and coverage}\label{sec:prelim}

We need only finitely many points to witness all intersections.
Let $G=(V,E)$ be a finite nonempty interval graph. We may therefore represent its vertices by nonempty
closed bounded intervals $I_v$. Indeed, choose one point in each given interval and one in each
nonempty pairwise intersection. Replace each interval by the closed hull of its own point and
its chosen intersection points. This preserves every edge and creates none.
Each new interval lies inside the original, so every color found at a point still covers it
in the original representation.

Fix a Grundy coloring $\sigma$ with $m$ colors. All colors $1,\dots,m$ occur, by the Grundy property
at a vertex of color~$m$. Write $\iv{A}$ for the indicator of a statement~$A$.

\paragraph{Columns.} Let $l_v$ be the left endpoint of~$I_v$. The \emph{columns} are the points of
$P=\{l_v:v\in V\}$, ordered from left to right. They have the following property.
\begin{itemize}[leftmargin=3.2em,topsep=3pt]
\item[(P)] Two intervals $I_u$ and $I_v$ meet if and only if they contain a common column.
\end{itemize}
Indeed, if $I_u$ and $I_v$ meet, then the larger of $l_u$ and~$l_v$ lies in both. The converse is immediate. The columns play the role of the elementary intervals of Pemmaraju, Raman and
Varadarajan~\citep[p.~35:12]{PRV2011} and of the cliques of a minimal clique cover of Narayanaswamy and Subhash
Babu~\citep[p.~50]{NSB2008}.

\paragraph{Coverage.} A column $p$ is \emph{covered at height~$h$} if $p\in I_v$ for a vertex~$v$ with
$\sigma(v)=h$. The \emph{coverage matrix} has rows $h=1,2,\dots$ and columns $p\in P$ in order.
Entry $(h,p)$ is $1$ if $p$ is covered at height~$h$ and $0$ otherwise. All rows above~$m$ are zero.

%% file: sec_rule.tex
\section{The column construction and the run rule}\label{sec:rule}

The procedure below applies to any $0/1$ matrix with finitely many ordered columns and rows $h=1,2,\dots$.
A column is covered at height~$h$ if its entry in row~$h$ is~$1$.

\paragraph{Status rows and credit rules.} A \emph{status row} is a word $X=X_1\cdots X_n$ over
$\{\stC,\stS,\stQ\}$ in which every~\stS\ has a~\stC\ next to it and no~\stQ\ has a~\stC\ next to it. A
\emph{status-based credit rule} assigns to every status row~$X$ and every position $i\in\{1,\dots,n\}$ a real number
$r(X,i)$, with $r(X,i)\ge0$ if $X_i\in\{\stC,\stS\}$ and $r(X,i)\le0$ if $X_i=\stQ$. We put $r(X,0)=r(X,n+1)=0$.

\begin{construction}[the column construction]\label{con:run}
Let $r$ be a status-based credit rule. The procedure builds sets $C_1\supseteq C_2\supseteq\cdots$ of columns and a
\emph{credit} $\kappa_u(h)$ for every $u\in C_h$. Two distinct columns of $C_h$ are \emph{neighbors in~$C_h$} if no column
of~$C_h$ lies strictly between them.
\begin{enumerate}[label=(\arabic*)]
\item The set $C_1$ consists of the columns covered at height~$1$, and $\kappa_u(1)=0$ for every $u\in C_1$.
\item For $h\ge2$, every $u\in C_{h-1}$ has a \emph{status} at height~$h$. The status is \stC\ (\emph{covered}) if
  $u$ is covered at height~$h$, \stS\ (\emph{supported}) if $u$ is not covered but a neighbor of~$u$ in $C_{h-1}$ is, and
  \stQ\ (\emph{quiet}) otherwise. The statuses of the columns of~$C_{h-1}$, from left to right, form the \emph{status
  row} $X$ of~$C_{h-1}$ at height~$h$.
\item Let $u$ be the column at position~$i$ of~$X$. If $u$ is covered or supported, or if $u$ is quiet and
  $\kappa_u(h-1)\ge-r(X,i)$, then $u$ stays (is put in~$C_h$) with $\kappa_u(h)=\kappa_u(h-1)+r(X,i)$. Otherwise
  $u$ \emph{dies}.
\end{enumerate}
\end{construction}

The updates are simultaneous. Write $u^-_h,u^+_h$ for the left and right neighbors of $u$ in~$C_h$, respectively.
A missing neighbor has credit zero. All transitions from $C_{h-1}$ to $C_h$ have $h\ge2$.

Restricting attention to rows that occur in Grundy colorings would still require us to test
every status row containing a~\stC. Indeed, every such row occurs at height~$2$ of a Grundy coloring. For each position~$i$, take a vertex
with interval $[i,i]$ and color~$1$, and add a second vertex with the same interval and color~$2$ exactly at
the positions marked~\stC. The covered positions determine all other statuses. The all-quiet row $\stQ^n$
for $n\ge1$ occurs at height~$3$ of this construction for $\stC^n$, above its last color.

\paragraph{The run rule.} A \emph{quiet run} is a maximal block of consecutive letters~\stQ.
A letter in the run has \emph{position} $(a,b)$ if $a$ letters of the run precede it and $b$ follow it.
Fix $q\in(0,1)$
and put
\begin{equation}\label{eq:cost}
  c(a,b)=\frac{q}{1-q}\bigl(1-q^{a+1}\bigr)\bigl(1-q^{b+1}\bigr)\qquad(a,b\in\mathbb Z,\ a,b\ge-1).
\end{equation}
The \emph{cost} $c(a,b)$ is nonnegative and symmetric in $a$ and~$b$, and it is $0$ if $a=-1$ or $b=-1$. The
\emph{run rule} with parameter~$q$ is the status-based credit rule with $r(X,i)=1$ if $X_i=\stC$, $r(X,i)=0$ if
$X_i=\stS$, and $r(X,i)=-c(a,b)$ if $X_i$ is a~\stQ\ at position $(a,b)$.

\begin{lemma}[credits]\label{lem:credits}
Run the procedure of \cref{con:run} with a status-based credit rule~$r$ on a $0/1$ matrix.
\begin{enumerate}[label=(\roman*)]
\item Every credit is at least~$0$.
\item If a column $u\in C_{h-1}$ is not in~$C_h$, then $u$ had status~\stQ\ at height~$h$, and
  $\kappa_u(h-1)<-r(X,i)$, where $X$ is the status row of~$C_{h-1}$ at height~$h$ and $i$ is the position of~$u$
  in~$X$.
\end{enumerate}
\end{lemma}

\begin{proof}
All credits start at zero. Covered and supported columns stay and lose nothing.
A quiet column stays exactly when its proposed new credit is nonnegative.
\end{proof}

\paragraph{Certificates.} We bound the change in a column's potential as if all columns stayed.
We require a drop of at least $\theta$ at an uncovered column and allow an increase of at most
$\lambda-\theta$ at a covered one. In \cref{sec:overview}, these amounts were $1/2$ and $5/2$,
giving $\lambda=3$ and $\lambda/\theta=6$.

\begin{definition}[certificates]\label{def:certificate}
A \emph{per-height certificate} for a status-based credit rule~$r$ is a quadruple $(\lambda,\theta,\nu,\mu)$ of real
numbers, with $\theta>0$ and $\lambda,\nu,\mu\ge0$, such that for every status row~$X$ that contains a~\stC\ and every
position~$k$ of~$X$,
\begin{equation}\label{eq:cert}
  \nu\,r(X,k)-\mu\bigl(r(X,k-1)+r(X,k+1)\bigr)\le\lambda\,\iv{X_k=\stC}-\theta.
\end{equation}
Its \emph{ratio} is $\lambda/\theta$.
\end{definition}

Testing only rows that contain a~\stC\ suffices, because only such rows occur at heights $2,\dots,m$ of a Grundy coloring, as shown in the proof of
\cref{thm:cert-bound}.

%% file: sec_proof.tex
\section{Proof of \texorpdfstring{\cref{thm:main}}{Theorem 1.1}}\label{sec:proof}

We separate the use of the interval representation from the choice of charges.
We sum the certificate inequalities at a survivor of maximum final credit (\cref{thm:cert-bound}).
We then need only check the run rule on a single row at a time (\cref{lem:runcert}).

\begin{theorem}[every certificate proves a bound]\label{thm:cert-bound}
Let $(\lambda,\theta,\nu,\mu)$ be a per-height certificate for a status-based credit rule, with $\nu\ge2\mu$, and let
$G$ be an interval graph with at least one vertex. Every Grundy coloring of~$G$ uses at most
$1+(\lambda/\theta)\bigl(\omega(G)-1\bigr)$ colors.
\end{theorem}

The hypothesis $\nu\ge2\mu$ holds for every per-height certificate, by \cref{thm:limit}. We keep
it so that the proof of \cref{thm:main} does not depend on \cref{sec:limits}.

\begin{lemma}[a tall column {\citep{PRV2011,NSB2008}}]\label{lem:tall}
Let $\sigma$ be a Grundy coloring of~$G$ with $m$ colors, and run the procedure of \cref{con:run} with a status-based
credit rule on its coverage matrix. For $1\le i\le m$, every vertex~$v$ with $\sigma(v)\ge i$ has a column of~$C_i$
in~$I_v$. In particular $C_m\neq\emptyset$.
\end{lemma}

\begin{lemma}[the certificate of the run rule]\label{lem:runcert}
Let $q\in(0,1)$. The quadruple $(\lambda,\theta,\nu,\mu)=(1+1/q,\,1-q,\,q+1/q,\,1)$ is a per-height certificate for
the run rule with parameter~$q$, and its ratio is $K(q)=(1+1/q)/(1-q)$. Moreover, \eqref{eq:cert} holds for these
numbers on every status row, including rows without a~\stC.
\end{lemma}

\begin{proof}[Proof of \cref{thm:main} from \cref{thm:cert-bound,lem:runcert}]
Take $q=\sqrt2-1$. By \cref{lem:runcert}, the run rule with parameter~$q$ has the per-height certificate
$(1+1/q,\,1-q,\,q+1/q,\,1)$, and $\nu=q+1/q=2\sqrt2\ge2=2\mu$. By \cref{thm:cert-bound}, every Grundy coloring of~$G$
uses at most $1+K(q)\bigl(\omega(G)-1\bigr)$ colors, where $K(q)=(1+1/q)/(1-q)=(2+\sqrt2)/(2-\sqrt2)=3+2\sqrt2$. The
statement about First-Fit follows, because every coloring produced by First-Fit is a Grundy coloring.
\end{proof}

\subsection{One height}\label{sec:height}

The certificate uses the neighbors before deletion, whereas the potential uses the neighbors that remain.
For $e\in C_h$ define the potential
\begin{equation}\label{eq:potential}
  \Phi_e(h)=\nu\,\kappa_e(h)-\mu\bigl(\kappa_{e^-_h}(h)+\kappa_{e^+_h}(h)\bigr).
\end{equation}

\begin{lemma}[one height]\label{lem:height}
Run the procedure of \cref{con:run} with a status-based credit rule~$r$ on a $0/1$ matrix, and let $\lambda$, $\theta$
and~$\nu$ be real numbers and $\mu\ge0$. Let $h\ge2$, let $e\in C_h$, let $X$ be the status row of~$C_{h-1}$ at
height~$h$, and let $k$ be the position of~$e$ in~$X$. If \eqref{eq:cert} holds for $X$ and~$k$, then
\[
  \Phi_e(h)-\Phi_e(h-1)\le\lambda\,\iv{e\text{ is covered at height }h}-\theta.
\]
\end{lemma}

\begin{proof}
Temporarily assign each old column its proposed new credit, even if negative. A neighbor that stays
remains the nearest on its side, since the sets are nested. A missing neighbor stays missing.
If a neighbor dies, its proposed credit was negative by \cref{lem:credits}. Its replacement has
nonnegative credit, with zero for a missing replacement. Thus the actual credit on each side is
at least the proposed one, even after several simultaneous deaths.

Since $e$ stays and $\mu\ge0$,
\begin{equation}\label{eq:change}
  \Phi_e(h)-\Phi_e(h-1)\le\nu\,r(X,k)-\mu\bigl(r(X,k-1)+r(X,k+1)\bigr).
\end{equation}
Now apply~\eqref{eq:cert} at~$k$.
\end{proof}

\begin{proof}[Proof of \cref{thm:cert-bound}]
Run \cref{con:run} on the coverage matrix. At each height $2\le h\le m$, an interval of color~$h$
contains a column of $C_{h-1}$ by \cref{lem:tall}. Thus the status row of $C_{h-1}$ at height~$h$ contains a~\stC,
and the certificate applies.

Choose $e$ of largest credit in $C_m$, which is nonempty by \cref{lem:tall}. It belongs to every $C_h$
for $1\le h\le m$, since the sets are nested. Let $R_e$ count its covered heights, including height~$1$.
All initial credits are zero and each final neighbor has credit at most $\kappa_e(m)$.
By \cref{lem:credits,lem:height},
\[
  0\le(\nu-2\mu)\kappa_e(m)\le\Phi_e(m)-\Phi_e(1)
    \le\lambda(R_e-1)-\theta(m-1).
\]
Choosing one interval of each covering color gives a clique at $e$, so $R_e\le\omega(G)$.
Rearranging yields $m\le1+(\lambda/\theta)\bigl(\omega(G)-1\bigr)$.
\end{proof}

\subsection{A surviving column}\label{sec:tall}

\begin{proof}[Proof of \cref{lem:tall}]
We use the argument of Pemmaraju, Raman and Varadarajan~\citep[Lemma~4.2]{PRV2011},
including $\sigma(v)=i$ as in the statement of~\citep[Lemma~1]{NSB2008}.
Induct on~$i$. For $\sigma(v)\ge i$, take $w=v$ if $\sigma(v)=i$ and otherwise take a neighbor $w$ of
color~$i$. In either case $I_v$ and $I_w$ meet. At $i=1$, a common column exists by~(P), and it belongs to~$C_1$ since $w$ has color~$1$.

For $i\ge2$, both intervals meet $C_{i-1}$ by induction. Choose $u\in I_v\cap C_{i-1}$ and
$z\in I_w\cap C_{i-1}$ minimizing the number of intervening columns of~$C_{i-1}$.
Any intervening column would be in $I_v\cup I_w$, which is an interval because $I_v$ and $I_w$ meet, and would give a closer pair.
Thus $u=z$ or they are neighbors. As $z$ is covered at height~$i$, $u$ is covered or supported and stays.
Taking $i=m$ and a vertex of color~$m$ gives the last claim.
\end{proof}

\subsection{The run-rule certificate}\label{sec:runcert}

The two factors in~\eqref{eq:cost} make the cost vanish one step beyond either end of a quiet run.
To see why we use powers of~$q$, expand the product. Along the run, $a+b$ is fixed, so only the terms
in $q^{a+1}$ and $q^{b+1}$ vary with the position. A step to a neighbor changes each exponent by one.
Choosing $\nu=q+1/q$ and $\mu=1$ cancels both varying terms in~\eqref{eq:cert}, since
$(q+1/q)q^{j+1}=q^j+q^{j+2}$ for $j\ge0$. This gives the identity
\begin{equation}\label{eq:identity}
  \Bigl(q+\frac1q\Bigr)c(a,b)-c(a-1,b+1)-c(a+1,b-1)=(1-q)\bigl(1+q^{a+b+2}\bigr)\qquad(a,b\ge0).
\end{equation}
Indeed, put $x=q^{a+1}$ and $y=q^{b+1}$. After factoring out $q/(1-q)$, the left side is
\[
  (q+1/q)(1-x)(1-y)-(1-x/q)(1-qy)-(1-qx)(1-y/q)
  =(q+1/q-2)(1+xy),
\]
and $q+1/q-2=(1-q)^2/q$.

\begin{proof}[Proof of \cref{lem:runcert}]
The parameter signs and ratio follow from $0<q<1$. Write $r_i=r(X,i)$, with $r_0=r_{n+1}=0$.
We bound $\nu r_k-r_{k-1}-r_{k+1}$ for $\nu=q+1/q$, including rows without a~\stC.

\emph{Covered.} Here $r_k=1$ and neither neighbor is quiet, so the expression is at most
$\nu=\lambda-\theta$.

\emph{Supported.} Here $r_k=0$ and a covered neighbor gains~$1$. On the other side the rate is
zero if the neighbor is missing, nonnegative if covered or supported, and $-q(1-q^{a'+1})>-q$
if quiet, since it is then at the end of a run of length $a'+1$. The expression is less than $-1+q=-\theta$.

\emph{Quiet.} At position $(a,b)$ the neighboring rates are $-c(a-1,b+1)$ and $-c(a+1,b-1)$.
At a run boundary the corresponding neighbor is supported or missing, and the formula gives zero.
By~\eqref{eq:identity} the expression is $-(1-q)(1+q^{a+b+2})<-\theta$.
\end{proof}

\subsection{The parameter \texorpdfstring{$q$}{q}}\label{sec:q}

For a general $q\in(0,1)$, the certificate of \cref{lem:runcert} has $\nu=q+1/q\ge2=2\mu$, since
$q+1/q-2=(1-q)^2/q$. \Cref{thm:cert-bound} then gives $m\le1+K(q)\bigl(\omega(G)-1\bigr)$ for every Grundy coloring
with $m$ colors of an interval graph~$G$ with at least one vertex, where
\begin{equation}\label{eq:K}
  K(q)=\frac{1+1/q}{1-q}=\frac{1+q}{q(1-q)}\qquad\text{and}\qquad
  K(q)-(3+2\sqrt2)=\frac{(3+2\sqrt2)\bigl(q-(\sqrt2-1)\bigr)^2}{q(1-q)}.
\end{equation}
The second identity follows by clearing the denominator, since $(3+2\sqrt2)(\sqrt2-1)=1+\sqrt2$ and
$(3+2\sqrt2)(\sqrt2-1)^2=1$, and it shows that $q=\sqrt2-1$ is the best choice. At $q=1/2$ all costs and credits
are rational, $K(1/2)=6$, and the bound reads $m\le1+6\bigl(\omega(G)-1\bigr)$, as in \cref{sec:overview}.

%% file: sec_limits.tex
\section{The limit of the method}\label{sec:limits}

Optimizing $q$ tells us how well the run rule performs. We now allow an arbitrary status-based
credit rule and show that no such rule can give a smaller certificate ratio.

\begin{theorem}[the limit]\label{thm:limit}
Let $(\lambda,\theta,\nu,\mu)$ be a per-height certificate for a status-based credit rule. Then $\nu>2\mu>0$, and
$\lambda/\theta\ge K(q)$, where $q$ is the root in $(0,1)$ of $q+1/q=\nu/\mu$. In particular every certificate has
ratio at least $3+2\sqrt2$, with equality only if $\nu/\mu=2\sqrt2$. For every $q\in(0,1)$, the run rule with
parameter~$q$ has a certificate with $\nu/\mu=q+1/q$ and ratio $K(q)$, by \cref{lem:runcert}, so that the bound is
attained.
\end{theorem}

For $t>2$ the roots of $q+1/q=t$ are positive with product~$1$, so exactly one lies in~$(0,1)$.
The proof uses a weighted sum of the certificate inequalities to eliminate the rates.

\begin{lemma}[averaging]\label{lem:average}
Let $r$ be a status-based credit rule, let $X$ be a status row of length~$n$, and put $r(X,i)=0$ for
$i\notin\{1,\dots,n\}$. Let $\lambda,\theta,\nu\ge0$, let
$\mu_d\ge0$ for $d$ in a finite set~$\Delta$ of nonzero integers, and suppose that
\begin{equation}\label{eq:cert-general}
  \nu\,r(X,k)-\sum_{d\in\Delta}\mu_d\,r(X,k+d)\le\lambda\,\iv{X_k=\stC}-\theta\qquad(1\le k\le n).
\end{equation}
Let $w_1,\dots,w_n\ge0$, put $w_i=0$ for $i\notin\{1,\dots,n\}$, and let $\gamma_i=\nu w_i-\sum_{d\in\Delta}\mu_dw_{i-d}$.
If $\gamma_i\ge0$ whenever $X_i\in\{\stC,\stS\}$ and $\gamma_i\le0$ whenever $X_i=\stQ$, then
\[
  \theta\sum_{i=1}^nw_i\le\lambda\sum_{i\colon X_i=\stC}w_i.
\]
\end{lemma}

\begin{proof}
Multiply~\eqref{eq:cert-general} by~$w_k$ and sum over~$k$. On the left, the coefficient of $r(X,i)$ is~$\gamma_i$, so
the left side is $\sum_i\gamma_i\,r(X,i)$, and every term is at least~$0$ by the signs of~$r$ and of~$\gamma$. The
right side is $\lambda\sum_{i\colon X_i=\stC}w_i-\theta\sum_iw_i$.
\end{proof}

For a certificate, $\theta>0$, so we may divide the conclusion of \cref{lem:average} by~$\theta$. Our tests use rows with one covered position. If we give that position weight one and meet
the sign conditions of \cref{lem:average}, the total weight is a lower bound on $\lambda/\theta$.
If we can give it weight zero while keeping the total weight positive, we rule out the proposed
coefficients altogether. The same tests will also handle the following two variants.

\begin{proposition}[other neighbor terms]\label{prop:variants}
Replace the neighbor term $\mu\bigl(r(X,k-1)+r(X,k+1)\bigr)$ of~\eqref{eq:cert} by one of the following, and keep the
rest of \cref{def:certificate}, with $r(X,i)=0$ for every $i\notin\{1,\dots,n\}$.
\begin{enumerate}[label=(\alph*)]
\item The term $\mu_L\,r(X,k-1)+\mu_R\,r(X,k+1)$, with $\mu_L,\mu_R\ge0$. Then $\nu>2\sqrt{\mu_L\mu_R}>0$ and
  $\lambda/\theta\ge K(q)\ge3+2\sqrt2$, where $q$ is the root in~$(0,1)$ of $q+1/q=\nu/\sqrt{\mu_L\mu_R}$.
\item The term $\sum_{d=1}^{D}\mu_d\bigl(r(X,k-d)+r(X,k+d)\bigr)$, for an integer $D\ge1$ and $\mu_1,\dots,\mu_D\ge0$.
  Then $\lambda/\theta\ge3+2\sqrt2$.
\end{enumerate}
\end{proposition}

\begin{proof}[Proof of \cref{thm:limit} and \cref{prop:variants}(b)]
We give a common proof, taking $D=1$ and $\mu_1=\mu$ for \cref{thm:limit}. Write
$\tau=\sum_{d=1}^D\mu_d$. Applying the inequality at the~\stS\ of $\stS\stC$ gives $\mu_1>0$,
since otherwise $\nu r(X,1)\le-\theta<0$, although $\nu\ge0$ and $r(X,1)\ge0$. The coefficients in \cref{lem:average} are
$\gamma_i=\nu w_i-\sum_{d=1}^D\mu_d(w_{i-d}+w_{i+d})$.

\paragraph{A necessary inequality.} We claim $\nu\ge2\tau$. Otherwise choose an integer $M>D$ with
$(2\tau-\nu)(M-D)\ge2\sum_{d=1}^D d\mu_d$. Use the row $\stS\stC\stS\stQ^{2M+2D+1}$.
Give the first three letters weight zero and index the quiet block by $-M-D\le x\le M+D$,
with weights $w(x)=\max(0,M-|x|)$. The first three coefficients vanish. A quiet position
of weight zero has $\gamma\le0$. At a positive weight, $|x-d|+|x+d|=2\max(|x|,d)$ gives
\[
  \gamma(x)\le(\nu-2\tau)w(x)+2\sum_{d=1}^D\mu_d\max(0,d-|x|).
\]
For $D\le |x|<M$ the sum vanishes, so $\gamma(x)<0$. For $|x|<D$ we have $w(x)>M-D$, so again $\gamma(x)\le0$.
Now \cref{lem:average} gives a contradiction, since the total weight is positive and the covered weight is~zero.

\paragraph{Choosing the parameter.} For $N\ge1$ take $Y_N=\stQ^N\stS\stC\stS\stQ^N$, indexed by
$-N-1\le j\le N+1$ with its~\stC\ at zero. If $\nu=2\tau$ and $\mu_d=0$ for $2\le d\le D$, put $w_j=N+2-|j|$. Within the row, $\gamma_j=0$ for $j\ne0$ and $\gamma_0=2\mu_1>0$.
By \cref{lem:average}, $\lambda/\theta\ge\sum_jw_j/w_0=N+2$ for arbitrarily large $N$, which is impossible.

In every remaining case there is $q\in(0,1)$ with
\[
  \eta(q):=\sum_{d=1}^D\mu_d(q^{d-2}+q^d)=\nu.
\]
Indeed, $\eta(0^+)=\infty$ since $\mu_1>0$, and $\eta(1)=2\tau\le\nu$. In case of equality, some $\mu_d$ with $d\ge2$ is positive, so
$\eta'(1)=2\sum_d(d-1)\mu_d>0$, so $\eta(q)<\nu$ just to the left of~$1$. Continuity on $(0,1]$ gives the required root.

\paragraph{A weighted row.} We give the supported positions the largest weight and let the weights
decay geometrically into the quiet runs. We subtract a constant on each run so that the weights
reach zero at the ends of the finite row. Let $A=(q+1/q)/2$, so $A\ge1$ and $Aq=(1+q^2)/2\le1$. On $Y_N$ put
\[
   w_0=1,\qquad w_{\pm1}=A,\qquad w_{\pm j}=A(q^{j-1}-q^N)\quad(2\le j\le N+1).
\]
At zero, $\sum_d\mu_d(w_{-d}+w_d)\le2A\sum_d\mu_d q^{d-1}=\nu$, so $\gamma_0\ge0$.
At $\pm1$ the weight is maximal, so $\gamma_{\pm1}\ge(\nu-2\tau)A\ge0$.

For the quiet positions, set $v_0=1$ and $v_i=Aq^{|i|-1}$ for $i\ne0$. Then
$w_i\ge v_i-Aq^N$ even outside the row, with equality at every quiet position.
For $j\ge2$ and $d\ge1$,
\[
  v_{j-d}+v_{j+d}\ge(q^{d-2}+q^d)v_j.
\]
Indeed, $v_{j+d}=q^d v_j$ and $v_{j-d}\ge Aq^{j+d-3}$ by $|j-d|\le j+d-2$ when $j\ne d$,
and by $1\ge Aq$ when $j=d$. Thus at every positive quiet index~$j$,
\[
  \sum_d\mu_d(w_{j-d}+w_{j+d})\ge\nu v_j-2\tau Aq^N\ge\nu w_j.
\]
By symmetry $\gamma_j\le0$ at all quiet positions. Applying \cref{lem:average} gives
\begin{equation}\label{eq:sumw}
  \frac{\lambda}{\theta}\ge\sum_j w_j
  =1+2A\left(\sum_{i=0}^Nq^i-Nq^N\right)
  \ \xrightarrow{N\to\infty}\ 1+\frac{2A}{1-q}=K(q).
\end{equation}
Here $Nq^N\to0$ since $0<q<1$. By~\eqref{eq:K}, $K(q)\ge3+2\sqrt2$, proving (b). For $D=1$ we have shown
$\nu>2\mu>0$ and $q+1/q=\nu/\mu$. Equality $\lambda/\theta=3+2\sqrt2$ requires $K(q)=3+2\sqrt2$, hence $q=\sqrt2-1$ by~\eqref{eq:K}
and $\nu/\mu=2\sqrt2$. The run rule attains $K(q)$ by \cref{lem:runcert}.
\end{proof}

\begin{proof}[Proof of \cref{prop:variants}(a)]
The rows $\stS\stC$ and $\stC\stS$ force $\mu_R,\mu_L>0$, respectively.
Put $\tilde\mu=\sqrt{\mu_L\mu_R}$ and $\rho=\sqrt{\mu_R/\mu_L}$.
Use each test above for $D=1$ with $\tilde\mu$ in place of~$\mu$, indexing the covered position by zero.
Replace its weights $\tilde w_i$ by $w_i=\rho^i\tilde w_i$. Then
\[
  \gamma_i=\nu w_i-\mu_Lw_{i+1}-\mu_Rw_{i-1}
  =\rho^i\bigl(\nu\tilde w_i-\tilde\mu(\tilde w_{i+1}+\tilde w_{i-1})\bigr).
\]
The signs are unchanged. The test on the long quiet block still has zero covered weight. On $Y_N$ the covered
weight is unchanged and the total weight cannot decrease, by symmetry and $\rho^j+\rho^{-j}\ge2$.
Thus the same contradictions and lower bound hold with $\tilde\mu$ in place of~$\mu$.
\end{proof}

In the termwise comparison of \cref{lem:height}, a death can move a surviving column closer.
With nonincreasing distance weights, this cannot increase the potential. The lower bound in \cref{prop:variants}(b)
requires no such monotonicity.

%% file: sec_discussion.tex
\section{Discussion}\label{sec:discussion}

\paragraph{The Grundy number.}
First-Fit reproduces any Grundy coloring if we present vertices in nondecreasing color order,
breaking ties arbitrarily. Indeed, when a vertex arrives, every smaller color is present at an earlier neighbor, and its own
color is absent there~\citep{GL1988,KST2016}. It follows that $\chiFF(G)$ is the Grundy number
of~$G$~\citep{CS1979}. Kierstead, Smith and Trotter call an interval graph with its interval
representation and Grundy coloring a wall, after a notion of Gy\'arf\'as and Lehel~\citep{GL1988,KST2016}.

To approximate the Grundy number of a nonempty interval graph, run First-Fit in any order.
If it uses $k$ colors, then $\omega(G)\le k\le\chiFF(G)<(3+2\sqrt2)\,\omega(G)$ by \cref{thm:main}.
This gives a polynomial-time $(3+2\sqrt2)$-approximation.
Bonnet, Foucaud, Kim and Sikora asked for the complexity of computing the Grundy number
of interval graphs exactly~\citep{BFKS2018}.

\paragraph{Pathwidth.}
For every graph~$G$ of pathwidth~$p$, Dujmovi\'c, Joret and Wood~\citep[Theorem~3.4]{DJW2012}
construct an interval graph~$H$ with $\omega(H)\le p+1$ and $\chiFF(G)\le\chiFF(H)$.
Belmonte et al.~\citep[Theorem~4.3]{BKLMO2022} give an exact algorithm for the Grundy number
that is fixed-parameter tractable in~$p$.

\paragraph{The gap for First-Fit.}
For each $\omega\ge1$, the optimal worst-case bound for deterministic online coloring of interval graphs
of clique number~$\omega$ is $3\omega-2$ colors~\citep{KT1981,CS1988,Slu1989}.
Bosek et al.~\citep[Theorem~4.1]{BFKKMM2012} describe the optimal algorithm.
For First-Fit, the lower bound of Kierstead, Smith and Trotter~\citep{KST2016} and \cref{thm:main}
give $5\le R\le3+2\sqrt2$. Trotter conjectures that $R=5$~\citep[Problem~4]{BFKKMM2012}.

Every status row with a~\stC\ occurs at height~$2$ of a Grundy coloring (\cref{sec:rule}).
Restricting the certificate tests to rows that actually occur therefore leaves
the lower bound in \cref{thm:limit,prop:variants} unchanged.
One possible route to a better bound is thus to use information about which rows can occur
at consecutive heights. Another is to use a potential outside the class studied here.